\documentclass[11pt,twoside,reqno]{amsart} 
\usepackage[utf8]{inputenc}
\usepackage[english]{babel}
\usepackage{graphicx}
\usepackage[width=160mm,top=25mm,bottom=25mm,bindingoffset=6mm,marginpar=2cm]{geometry}
\usepackage{comment}
\usepackage{verbatim}
\usepackage{float}
\usepackage{xspace}
\usepackage{latexsym}
\usepackage{amsthm}
\usepackage{amsmath}
\usepackage{amssymb}
\usepackage{mathrsfs}
\usepackage[normalem]{ulem}
\usepackage{color}
\usepackage{xcolor}
\usepackage{hyperref}
\usepackage{mparhack}

\newcommand{\annotation}[1]{\marginpar{\small\itshape\color{red}#1}}

\numberwithin{equation}{section}

\newtheorem{theorem}{Theorem}[section]
\newtheorem{proposition}[theorem]{Proposition}
\newtheorem{lemma}[theorem]{Lemma}
\newtheorem{remark}[theorem]{Remark}
\newtheorem{corollary}[theorem]{Corollary}
\newtheorem{definition}[theorem]{Definition}

\DeclareMathOperator{\ric}{Ric}

\DeclareMathOperator{\diam}{diam}

\DeclareMathOperator{\inj}{inj}
\DeclareMathOperator{\cut}{cut}

\author{Alexander Sandhu}
\address{(Alexander Sandhu) Department of Mathematical and Statistical Sciences, University of Alberta, Edmonton, Alberta, Canada T6G 2N8}
\email{sandhu1@ualberta.ca}

\author{Giulio Sanzeni}
\address{(Giulio Sanzeni) Department of Mathematical and Statistical Sciences, University of Alberta, Edmonton, Alberta, Canada T6G 2N8}
\email{sanzeni@ualberta.ca}

\author{Eric Woolgar}
\address{(Eric Woolgar) Department of Mathematical and Statistical Sciences and Theoretical
Physics Institute, University of Alberta, Edmonton, Alberta, Canada T6G 2N8}
\email{ewoolgar@ualberta.ca}

\begin{document}

\title[Causal structure rigidity]{Causal structure rigidity of conformally stationary spacetimes with spacelike conformal boundary}
\date{\today}

\begin{abstract}
    We prove that conformally stationary spacetimes whose conformal boundary consists of two disjoint spacelike hypersurfaces and whose null geodesics have no conjugate points but satisfy a focusing-at-infinity property must be conformally isometric to de Sitter spacetime.
\end{abstract}

	
\maketitle

\begin{center}\textit{Dedicated to the memory of Rafael D Sorkin}\end{center}
\vskip 1 true cm

\section{Introduction}\label{section introduction}
\setcounter{equation}{0}

\noindent The well-known boundary rigidity problem asks whether the geometry of a Riemannian manifold can be reconstructed from a knowledge of the distances between points on its boundary. Then a natural question for general relativity is whether the spacetime geometry can be determined from the travel times of null geodesics that begin at past infinity and arrive at future infinity. As stated, the problem may make no sense. Null geodesics do not have a notion of (nonzero) proper time (Lorentzian length). Coordinate time is in general not invariantly defined, and when there is an invariantly defined travel time, the statement of the problem suggests that it may be infinite. 

However, conformal transformations can make the travel times finite, and one can ask to recover the conformal geometry of spacetime from the travel time data. In general, such travel time data would depend on the choice of conformal factor. But in some cases, there may be a canonical choice. In these spacetimes (with a few additional conditions, see below) we can define a bounded travel time for null geodesics in a canonical way. Within this class, we would still have to solve an inverse problem to recover the conformal geometry. Such problems are often addressed using analytical machinery. But special cases are simpler, and can yield to straightforward geometrical considerations. Herein we will consider just such a special case.

Recall the conformal geometry of de Sitter spacetime. This spacetime embeds conformally isometrically into the Einstein static cylinder. A representative metric for the conformal class is then $-d\eta^2+\textit{can}$ on $(-\pi/2,\pi/2)\times {\mathbb S}^n$ where `$\textit{can}$' is the \emph{canonical} or \emph{round} metric (with sectional curvatures $1$) on the $n$-sphere (if we take spacetime to be $(n+1)$-dimensional). We may extend the metric to the two spacelike hypersurfaces $\{\eta=\pm \pi/2\}$ in the Einstein static cylinder. These surfaces, denoted $\mathscr{I}^+$ (future infinity) and $\mathscr{I}^-$ (past infinity), represent the locus of ``idealized endpoints at infinity'' of causal curves. If $p\in \mathscr{I}^-$, every null geodesic from $p$ is achronal and refocuses at some point $q\in \mathscr{I}^+$ which we will refer to as the \emph{spacetime antipode} of $p$.

We now pose a question. Say a spacetime has conformal infinity comprising two disjoint components, each of which are spacelike hypersurfaces, one in the past and one in the future. Say that each point of the past component has a spacetime antipode on the future component. Is the spacetime conformally de Sitter? 

To pose the question somewhat more precisely, we introduce the following four definitions.

\begin{definition}[de Sitter-like spacetime]\label{definition1.1}
An $(n+1)$-dimensional (distinguishing) spacetime $(M,g)$ will be called a \emph{de Sitter-like spacetime} if there exists a distinguishing spacetime $(\mathcal{M},\tilde{g})$ into which $(M,g)$ embeds conformally isometrically such that
\begin{itemize}
\item [i)] the closure ${\bar M}$ of $M$ in ${\mathcal M}$ is a manifold-with-boundary whose interior is $M$, 
\item [ii)] there is a $C^2$ function $u:{\bar M}\to {\mathbb R}$ that is positive on $M$ and $u=0$, $du\neq 0$ on $\partial \bar{M} :={\bar M}\backslash M$,
\item [iii)] ${\bar g}=u^2 g$ extends to a $C^2$ Lorentzian metric on ${\mathcal M}$, 
\item [iv)] $\partial \bar{M}\hookrightarrow (\mathcal{M},\tilde{g})$ is spacelike, and
\item [v)] $\partial \bar{M}$ consists of two disjoint connected components $\partial \bar{M}=\mathscr{I}^-\sqcup\mathscr{I}^+$, $\frac{\partial}{\partial u}$ points into $M$ at each point of $\mathscr{I}^-$, and $\frac{\partial}{\partial u}$ points away from $M$ at each point of $\mathscr{I}^+$. 
\end{itemize}
\end{definition}
\noindent The $C^2$ requirements on $u$ and ${\bar g}$ suffice for what follows but we do not claim they are necessary. When they hold, condition (iv) is then equivalent to the requirement that $\ric_g=ng+o(1)$.

Next we restrict attention to de Sitter-like spacetimes that admit a timelike conformal Killing vector field.

\begin{definition}[Globally conformally stationary and globally conformally static de Sitter-like spacetime]\label{definition1.2}
We will say that a spacetime is \emph{globally conformally stationary and de Sitter-like} if it is de Sitter-like and admits a conformal Killing vector field $\frac{\partial}{\partial \eta}$, and which extends to a timelike non-vanishing conformal Killing vector field $K$ on the conformal completion $({\bar M},{\bar g})$ such that $|K|_g :=\sqrt{-g(K,K)}=u^{-1}+{\mathcal O}(1)$, where $u$ is a defining function for $\mathscr{I}$ in Definition \ref{definition1.1}. We require that the domain of the integral curves of $K$ be $-k\le \eta\le k$ for some $k>0$, such that the past endpoints at $\eta=-k$ lie on $\mathscr{I}^-$ and the future endpoints at $\eta=k$ lie on $\mathscr{I}^+$.
Furthermore, we will say that the spacetime is \emph{globally conformally static and de Sitter-like} if in addition the integral curves of $\frac{\partial}{\partial\eta}$ are hypersurface orthogonal. 
\end{definition} 

\noindent It then follows that we can write the metric as $g={\bar g}/u^2$ where $\pounds_{\frac{\partial}{\partial \eta}}{\bar g}=0$, so we can consider a de Sitter-like spacetime $(M,g)$ to embed conformally isometrically in a stationary spacetime $({\mathcal M},\tilde{g})$ such that $\tilde{g}|_{\bar{M}}$ is conformal to $\bar{g}$ (below we show that $\tilde{g}|_{\bar{M}}=N^2(x)\,\bar{g}$). Assuming $(\mathcal{M},\tilde{g})$ is distinguishing, hence chronological, and stationary with respect to a complete timelike Killing vector field $\frac{\partial}{\partial\eta}$, by {\cite[Theorem 1.1]{JS}} (see also \cite{Harris}) we have $\mathcal{M}\simeq \mathbb{R}\times \mathcal{S}\ni (\eta,x)$ where $\mathcal{S}$ is diffeomorphic to the space $\Sigma$ of integral curves of $\frac{\partial}{\partial\eta}$. Since $(\mathcal{M},\tilde{g})$ is distinguishing, by {\cite[Theorem 1.2]{JS}} $\tilde{g}$ admits a global \textit{standard stationary splitting}
\footnote
{Instead of distinguishing, we may ask for $\mathcal{S}$ to be a global spacelike section, see {\cite[Lemma 3.3]{JS}}: a stationary spacetime $(M,g)$ with respect to a complete timelike Killing vector field $\frac{\partial}{\partial\eta}$ which admits a spacelike hypersurface $\mathcal{S}$ which is crossed exactly once by any integral curve of $\frac{\partial}{\partial\eta}$ has standard stationary form as in \eqref{eq1.1} and $M\simeq \mathbb{R}\times\mathcal{S}$.}
\begin{equation}
\label{eq1.1}
    \tilde{g}= - \left ( N(x) d\eta +{\tilde \omega}_x \right )^2 +{\tilde h}_x. 
\end{equation}
A de Sitter-like spacetime $(M,g)$ embeds conformally isometrically into $(\mathcal{M},\tilde{g})$, hence 
\begin{equation}
\label{eq1.2}
g = F^2(\eta,x) \left [ - \left ( N(x) d\eta +{\tilde \omega}_x \right )^2 +{\tilde h}_x\right ] .
\end{equation}
The 1-form ${\tilde \omega}_x$ and the positive-definite symmetric $(0,2)$-tensor ${\tilde h}_x$ are Lie-dragged by $\frac{\partial}{\partial \eta}$ (so there are coordinates in which their components are $\eta$-independent). Moreover, ${\tilde \omega}_x$ and ${\tilde h}_x$ annihilate $\frac{\partial}{\partial \eta}$ so we can regard them as being pulled back (under inclusion $\iota_{\eta}:\Sigma\hookrightarrow M:\sigma\mapsto(\eta,\sigma)$) to the smooth quotient manifold $\Sigma$ obtained by identifying points along the same integral curve of $\frac{\partial}{\partial \eta}$ is a smooth Riemannian manifold. 
Now we factor out the function $N(x)$ and define $\frac{1}{u}:=FN$, $\omega_x:=\frac{{\tilde \omega}_x}{N}$ and $h_x:=\frac{{\tilde h}_x}{N^2}$ to write 
\begin{equation}
\label{eq1.3}
g = \frac{1}{u^2(\eta,x)} \left [ - \left ( d\eta +\omega_x \right )^2 +h_x\right ] .
\end{equation}
Then 
\begin{equation}
\label{eq1.4}
\bar{g} = - \left ( d\eta +\omega_x \right )^2 +h_x
\end{equation}
is the line element of a conformally completed (stationary) metric whose conformal infinity consists of the spacelike hypersurfaces $\{\eta=\pm k\}$.

\begin{definition}[Quotient manifold, projection maps, optical metric]\label{definition1.3}
Define $\pi:{\bar M}\to\Sigma:=\bar{M}/ \sim:r\mapsto [r]$ where $r_1\sim r_2$ if and only if $r_1$ and $r_2$ belong to the same extended integral curve of $\frac{\partial}{\partial \eta}$. Let $\pi^-$ denote the restriction of $\pi$ to $\mathscr{I}^-$ and let $\pi^+$ denote the restriction of $\pi$ to $\mathscr{I}^+$. We refer to $\pi$, $\pi^-$, and $\pi^+$ as \emph{projection maps} or simply \emph{projections}. Note that $\pi^-$ and $\pi^+$ are invertible.
Define $h(\pi_*X,\pi_*Y):=h_x(X,Y)$ for any $X,Y\in T_x\bar{M}$. Then $\Sigma$ is called the \emph{quotient, optical, or Fermat manifold} and $h$ defines a Riemannian metric on $\Sigma$ called the \emph{quotient, optical, or Fermat metric}. 
\end{definition}
\noindent In \cite[Theorem 1.1 and Remark 2.2]{JS} (which extends work of \cite{Harris}) it is shown that $\Sigma$ is diffeomorphic to ${\mathcal S}$.


Next we need to define the key property that characterizes the special case in which we will be able to solve the inverse problem that we are posing.


\begin{definition}[Antipodes]\label{definition1.4}
Let $(M,g)$ be a globally conformally stationary de Sitter-like spacetime and let $\frac{\partial}{\partial \eta}$ be a timelike conformal Killing vector field. We will refer to $p$ and $q$ as \emph{spacetime antipodes} if every null geodesic from $p\in\mathscr{I}^-$ ends at $q\in\mathscr{I}^+$ (though $p$ and $q$ lie outside spacetime, in the conformal completion). Define the \emph{antipode map} $A:\mathscr{I}^-\to \mathscr{I}^-$ such that $A(p)$ is the past endpoint on $\mathscr{I}^-$ of the extended integral curve of $\frac{\partial}{\partial \eta}$ whose future endpoint is $q\in \mathscr{I}^+$ where $q$ is the spacetime antipode of $p$. Dually, define $A^{\dag}:\mathscr{I}^+\to \mathscr{I}^+$. We will say that $p$ and $A(p)$, $p\in\mathscr{I}^-$, or $q$ and $A^{\dag}(q)$, $q\in\mathscr{I}^+$, are \emph{antipodes} (or $(p,A(p))$ or $(q,A^{\dag}(q))$ are \emph{antipodal pairs}).

Finally, for $\Sigma$ the quotient manifold obtained by identifying points of ${\bar M}$ belonging to the same extended integral curve of $\frac{\partial}{\partial \eta}$, define $A^*:\Sigma\to\Sigma:x\mapsto A^*(x):=\pi^-\circ A\circ \left ( \pi^-\right )^{-1}(x) = \pi^+\circ A^{\dag}\circ \left ( \pi^+\right )^{-1}(x)$. We will say that $x$ and $A^*(x)$ are \emph{antipodes} (or $(x,A^*(x))$ is an \emph{antipodal pair}) in the quotient manifold $\Sigma$.
\end{definition}

Now we are able to state our main result.

\begin{theorem} \label{theorem main result}
Let $(M,g)$ be a globally conformally stationary de Sitter-like spacetime, $\dim M=n+1$, with respect to a timelike conformal Killing vector field $\frac{\partial}{\partial\eta}$. Assume that
\begin{itemize}
    \item  the focusing property holds, i.e., every $p\in\mathscr{I}^-$ has a null achronally related spacetime antipode $q\in\mathscr{I}^+$, i.e., $q\in \left ( J^+(p)\backslash I^+(p)\right ) \cap\mathscr{I}^+$, and
    \item the antipode map $A:\mathscr{I}^-\to\mathscr{I}^-$ is an involution, i.e., $A(A(p))=p$ for all $p\in \mathscr{I}^-$.
\end{itemize}
Then $(M,g)$ is conformally isometric to de Sitter spacetime.
\end{theorem}

By \emph{conformally isometric}, we mean that there is a conformal isometry acting freely in the interior (i.e., the conformal factor does not vanish in $M$); see Remark \ref{remark6.1}.

We stress that we are not imposing energy conditions. If we were to impose the null energy condition, the null splitting theorem of Galloway \cite{Galloway1} would be available. Moreover, Einstein spacetimes clearly satisfy the null energy condition and \cite[Theorem 1.1]{Galloway2} shows that an asymptotically simple positive Einstein spacetime is isometric to de Sitter if it contains a null line. Subsequently, \cite[Theorem 1.2]{GS} showed that the asymptotic simplicity assumption could be replaced by global hyperbolicity. 

Herein we do not assume asymptotic simplicity since our notion of antipodes implies that null geodesics beginning on $\mathscr{I}^-$ reach $\mathscr{I}^+$ and this suffices for our purposes.
We also do not prescribe the geometry (or topology) of the connected components $\mathscr{I}^{\pm}$. If we were to assume that one of the components of $\mathscr{I}$ were a round sphere (as in the de Sitter case), then the problem would become trivial since we could just drag the geometry along the integral curves of $\frac{\partial}{\partial \eta}$. This would fix the spacetime geometry without any need to appeal to the existence of antipodes. Hence we make no such assumption. The existence of antipodes alone will suffice.

Our theorem is inspired by a similar results for asymptotically anti-de Sitter spacetimes \cite{Pat_Woolg}. However, there are differences between that case and the work describe here. In the case of \cite{Pat_Woolg}, $\mathscr{I}$ is connected and the (conformal) geometry of $\mathscr{I}$ is prescribed, and antipodal pairs can be defined using only the geometry of $\mathscr{I}$. In the present case $\mathscr{I}$ has two connected components. Integral curves of $\frac{\partial}{\partial \eta}$ can be used to identify points in one component with points in the other and with the quotient manifold obtained by identifying points along these curves, but since the geometry of $\mathscr{I}$ is not prescribed, antipodes on this manifold cannot be defined unless we have additional information which for us is provided by the existence of spacetime antipodes.

\subsection*{Organization of the paper}
In \S \ref{section stationary spacetime} we describe the relation between the null geodesics of a globally conformally stationary spacetime and the projected Riemannian curves on the quotient manifold, the magnetic geodesics. We discuss the magnetic flow and the associated Ma\~n\'e action. In \S \ref{section Finslerian Fermat manifolds} we recall the definition of a Finslerian Fermat metric on a spacelike slice of a stationary spacetime, the Fermat principle, and the Finslerian Hopf--Rinow theorem. In \S\ref{section compactness} we prove the compactness of the quotient manifold of the conformal completion of every globally conformally stationary de Sitter-like spacetime such that every point of the conformal boundary has a null achronally related antipode. In \S\ref{section Blaschke} we recall the definition of Blaschke manifolds and prove that the quotient manifold with the above antipodal property is a Blaschke manifold conformally isometric to the canonical round $n$-sphere. In \S \ref{section main proof} we give a proof of Theorem \ref{theorem main result}.

\subsection*{Acknowledgments} GS is partially supported by a Pacific Institute for the Mathematical Sciences postdoctoral fellowship PIMS-20261210-PDF.
EW's research is supported by Natural Sciences and Engineering Research Council of Canada Discovery Grant RGPIN--2022--03440. The genesis of this paper lies in discussions the third author had with the influential physicist Rafael D Sorkin over 30 years ago, who recently passed away and to whose memory this work is dedicated.

\subsection*{Data availability statement} This manuscript has no associated data.

\subsection*{Conflict of interest statement} The authors have no conflicts of interest.

\section{Stationary spacetime and magnetic flow}\label{section stationary spacetime}
\setcounter{equation}{0}

\subsection{Magnetic geodesics}\label{subsection2.1} 

Consider a null geodesic $\gamma$ in the spacetime $(M,g)$ with $g$ as in equation \eqref{eq1.3}, so $\gamma$ is a smooth curve satisfying $g(\dot{\gamma},\dot{\gamma})=0$ and 
\begin{equation}
\label{eq null geodesic equation}
    \nabla_{\dot{\gamma}}\dot{\gamma}=0,
\end{equation}
where $\nabla$ is the Levi--Civita connection compatible with $g$. Define the \emph{optical metric} $h$ and let $D$ be the Levi--Civita connection compatible with it. Denote by $\sigma=\pi\circ\gamma\circ\psi^{-1}$ the image of $\gamma$ under the submersion $\pi$ that maps spacetime to the quotient manifold $(\Sigma,h)$, together with the reparametrization $\psi$ defined so that $\tau:=\psi(t)$ is a unit speed parameter for $\Sigma$ (recalling that $t$ is an affine parameter for $\gamma$). If $v=\frac{d\sigma}{d\tau}$ denotes the resulting $h$-unit tangent field to $\sigma$, then we have
\begin{equation}
\label{eq2.2}
D_{v}v =Y (v),
\end{equation}
where $Y(\cdot)=h^{-1}\left (\cdot,(d\omega)(v)\right )$.
Solutions of \eqref{eq2.2} are called \emph{magnetic geodesics} of the \emph{magnetic system} $(\Sigma,h,\omega)$. See \cite[Appendix A]{Pat_Woolg} or \cite{Stefanov} for further details.

Let $S\Sigma:=\{z=(x,v)\in T\Sigma : h_x(v,v)=1 \}$. Let $\phi_{\tau}: S\Sigma \rightarrow S\Sigma$ be the \emph{magnetic flow} on $(\Sigma,h)$:
\begin{equation}
\label{eq2.3}
\phi_{\tau}(x,v)=(\sigma(\tau),\dot{\sigma}(\tau)),
\end{equation}
namely $\sigma$ satisfies \eqref{eq2.2} with initial conditions $\sigma(0) = x\in\Sigma$, $\dot{\sigma}(0) = v\in T_{\sigma(0)} \Sigma$. 
Next, let $\frac{1}{n!}(d\omega)^{\wedge n}$ denote the volume form on the cotangent bundle $T^*M$. Since this is a vector bundle, the fibres can be given the Euclidean metric, which we can write in polar coordinates. Evaluating the volume form on a ``radial'' tangent vector $p$ of norm $1$, we obtain the volume form on the unit sphere bundle $SM$. The associated \emph{Liouville measure} will be denoted by $d\mu_L$. We will assume for now that integrals with respect to Liouville measure are well-defined. Later we will show that our assumption on the existence of antipodes will imply that $\Sigma$ is compact, see Proposition \ref{proposition Sigma is compact}, making this assumption unnecessary.

\begin{remark}\label{remark2.1}
The magnetic flow preserves $\mu_L$, namely 
\begin{equation}
(\phi_{\tau})_* \mu_L = \mu_L
\end{equation}
or equivalently, given $f:S\Sigma \rightarrow \mathbb{R}$, we have
\begin{equation}
\label{eq2.5}
    \int_{S\Sigma} f(\phi_{\tau})\,d\mu_L := \int_{S\Sigma} f\,\,d\left ((\phi_{\tau})_*\mu_L\right ) = \int_{S\Sigma} f\,d\mu_L. 
\end{equation}
\end{remark}

The travel time along a null geodesic in a conformally completed stationary spacetime (where the conformal factor is the square of the lapse) equates to a line integral, known as the Ma\~n\'e action, taken over a magnetic geodesic on the quotient manifold.
\begin{definition}[Ma\~n\'e action]\label{defintion2.2}
The \emph{Ma\~n\'e action} of a curve $\sigma:[0,c]\rightarrow \Sigma$ is
\begin{equation}
\label{eq2.6}
\begin{split}
\mathscr{A}_\omega(\sigma|_{[0,c]}):=&\, L_{h}(\sigma|_{[0,c]})-\int_{\sigma|_{[0,c]}}\omega \\ =&\, \int_0^c \left ( |\dot{\sigma}(\tau)|_{h}-\omega_{\sigma(\tau)}(\dot{\sigma}(\tau)\right ) \, d\tau.
\end{split}
\end{equation}
\end{definition}
When $\sigma$ is unit speed, we have
\begin{equation}
\label{eq2.7}
\begin{split}
\mathscr{A}_\omega(\sigma|_{[0,c]})=&\, \int_0^c \left ( 1-\omega_{\sigma(\tau)}(\dot{\sigma}(\tau) \right )\,d\tau\\
=&\, \int_0^c a(\phi_{\tau} (z))\,d\tau,
\end{split}
\end{equation} 
where $a:S\Sigma\rightarrow \mathbb{R}:z=(x,v)\mapsto a(z)$ is defined by
\begin{equation}\label{eq def a(z)}
a(z) := 1 - \omega_x(v).
\end{equation}

\begin{lemma} \label{lemma a is positive}
For a conformally stationary de Sitter-like spacetime with conformal Killing vector field $\frac{\partial}{\partial \eta}$, the $\eta$-level sets  are spacelike and
for all $z=(x,v)\in S\Sigma$ we have
    \begin{equation}
    \label{eq2.9}
        a(z)> 0.
    \end{equation}
\end{lemma}

\begin{proof}
First we must prove that $\eta$-level sets are spacelike. Letting $\nabla \eta:=g^{-1}(d\eta,\cdot)$, using $\iota$ to denote the interior product (so for example $\iota_v\Theta=\Theta(v)=\Theta_i v^i$ for $\Theta$ a 1-form and $v$ a vector field), and using the Leibniz rule, we get that
\begin{equation}
\label{eq2.10}
\begin{split}
\frac{\partial}{\partial \eta} \left ( g(\nabla\eta,\nabla\eta)\right ) =&\, \pounds_{\frac{\partial}{\partial \eta}} \left ( g(\nabla\eta,\nabla\eta)\right )\\
=& 2g\left ( \nabla\eta, \pounds_{\frac{\partial}{\partial \eta}} \nabla\eta \right ) +\left ( \pounds_{\frac{\partial}{\partial \eta}} g \right ) (\nabla \eta,\nabla \eta)\\
=& 2\iota_{\nabla\eta}g\left ( \cdot, \pounds_{\frac{\partial}{\partial \eta}} \nabla\eta \right ) +\left ( \pounds_{\frac{\partial}{\partial \eta}} g \right ) (\nabla \eta,\nabla \eta)\\
=&\, 2\iota_{\nabla\eta} \left ( \pounds_{\frac{\partial}{\partial \eta}}\left ( g(\cdot,\nabla\eta)\right )\right ) -\left ( \pounds_{\frac{\partial}{\partial \eta}} g\right ) (\nabla \eta,\nabla \eta)\\
=&\, 2\iota_{\nabla\eta} \left ( \pounds_{\frac{\partial}{\partial \eta}}\left ( d\eta \right )\right ) -\left ( \pounds_{\frac{\partial}{\partial \eta}} g\right ) (\nabla \eta,\nabla \eta) .
\end{split}
\end{equation}
Then by Cartan's magic formula applied to the Lie derivative of the 1-form $g(\nabla\eta,\cdot)$ we get
\begin{equation}
\label{eq2.11}
\pounds_{\frac{\partial}{\partial \eta}}d\eta =\iota_{\frac{\partial}{\partial \eta}} d(d\eta) + d\left ( \iota_{\frac{\partial}{\partial \eta}}d\eta\right ) =0.
\end{equation}
Hence 
\begin{equation}
\label{eq2.12}
\frac{\partial}{\partial \eta} \left ( g (\nabla\eta,\nabla\eta ) \right ) = -\left ( \pounds_{\frac{\partial}{\partial \eta}} g\right ) (\nabla\eta,\nabla\eta) = -\alpha g(\nabla \eta,\nabla \eta)
\end{equation}
for some function $\alpha$ (since $\frac{\partial}{\partial \eta}$ is conformally Killing so $\pounds_{\frac{\partial}{\partial \eta}} g = \alpha g$). Then $g (\nabla \eta,\nabla \eta )=Ae^{-\int \alpha}$ where the integral is taken along an integral curve of $\frac{\partial}{\partial \eta}$ and $A$ is independent of $\eta$, and so solutions cannot change sign along an integral curve. Therefore, if any $\eta$-level set is spacelike, they all are. To complete the argument, observe that $\mathscr{I}^-$ is spacelike and is the $-k$-level set of $\eta$.

Finally, since every $\eta$-level set is a spacelike slice, we have $h_x(v,v)-\left ( \omega_x(v)\right )^2>0$ for all $z=(x,v)\in S\Sigma$. However $h_x(v,v)=1$.
\end{proof}

\begin{remark}\label{remark euler-lagrange equation}
Solutions of the Euler--Lagrange equations for the Ma\~n\'e action are arbitrary reparametrizations of the solutions of Equation \eqref{eq2.2}. That is, they are magnetic geodesics up to parametrization. 
\end{remark}


\subsection{Antipodes}\label{subsection2.2} 
The next proposition says that null geodesics connecting antipodal points of the conformal boundary project to magnetic geodesics connecting antipodal points of the quotient manifold.


\begin{proposition}\label{proposition antipodal points}
    Let $p\in\mathscr{I}^-$ and $q\in\mathscr{I}^+$ be antipodal points. Let $x:=\pi^-(p)$ and $y:=\pi^+(q)=\pi^-(A(p))$. Then $y=A^*(x)$.
\end{proposition}

\begin{proof}
    By definition of $A(p)$, $q$ and $A(p)$ lie on the same extended integral curve of $\frac{\partial}{\partial \eta}$. Hence we have $x:=\pi^-(p)$ and $y:=\pi^+(q)=\pi^-(A(p))$.
Therefore we obtain
\begin{equation}
\label{eq2.13}
    A^*(x)=A^*\left ( \pi^-(p)\right ) =\left ( \pi^-\circ A \circ (\pi^-)^{-1}\right ) \left ( \pi^-(p)\right ) =\left ( \pi^-\circ A\right ) (p) =\pi^-(A(p))  =y.
\end{equation}
\end{proof}

\begin{lemma}\label{A^* involutive}
    Let $p\in\mathscr{I}^-$ with $x:=\pi^-(p)$. If $A(A(p))=p$, then $A^*(A^*(x))=x$.
\end{lemma}

As this is an identity, we omit a proof.

\begin{definition}\label{definition2.7}
Let $\sigma(t)$ be a unit speed magnetic geodesic of $(\Sigma,h)$ with $\sigma(0)=x$ and $\dot{\sigma}(0) = v$ whose spacetime lift is a null geodesic $\gamma(t) = (\eta(t),\sigma(t))$ starting from $\eta(0)= (-k,x)\in\mathscr{I}^-$ and 
ending
at the antipode $(k,A^*(x))\in\mathscr{I}^+$. For $z=(x,v)=(\sigma(0), \dot{\sigma}(0))\in S\Sigma$, we define $\tau$
such that $\eta(\tau(z))=k$. 
\end{definition}

\noindent Hence $\sigma(\tau(z)) = A^*(x)$. Since $\gamma$ is a null geodesic, we have
\begin{equation}
\label{eq2.14}
    \dot{\eta}(t)=\sqrt{h_{\sigma(t)}(\dot{\sigma}(t),\dot{\sigma}(t))}-\omega_{\sigma(t)}(\dot{\sigma}(t))=1-\omega_{\sigma(t)}(\dot{\sigma}(t))\equiv a(\phi_t(z)).
\end{equation}
Therefore the Ma\~n\'e action of every magnetic geodesic $\sigma|_{[0,\tau(z)]}$ connecting antipodal points of the quotient manifold $(\Sigma,h)$ is a constant (i.e., is independent of the choice of geodesic) and takes the (finite) value
\begin{equation}
\label{eq:T=2a}
\mathscr{A}_\omega \left ( \sigma|_{[0,\tau(z)]}\right ) = \int_0^{\tau(z)} a(\phi_t(z))\,dt = \int_0^{\tau(z)} \dot{\eta}(t)\,dt = \eta(\tau(z)) - \eta(0) = k-(-k) = 2k=:T. 
\end{equation}

In another direction, the presence of antipodes implies the following topological consequence.
\begin{lemma}[Simple connectivity of the quotient manifold]\label{lemma2.8}
The existence of the antipodal map $A^*$ implies that the quotient manifold is simply connected.
\end{lemma}

\begin{proof}
By way of contradiction, assume that the quotient manifold $\Sigma$ is not simply connected, so there is a covering space $\varphi:{\mathcal U}\to\Sigma$ such that $\varphi$ is many-to-one. We need only pass to a double cover ${\tilde \Sigma}$. The pullback is a local isometry and as well we can define a magnetic structure $\varphi^*\omega$ by pullback of $\omega$ from $\Sigma$ to the covering space. For some $p\in \Sigma$, let $q:=A^*(p)$. By assumption, there exist points $Q_1,Q_2\in {\mathcal U}$ such that $\varphi(Q_1)=q=\varphi(Q_2)$ but $Q_1\neq Q_2$. Let $P$ be such that $\varphi(P)=p$. Then there is a sequence $\{V_i\}$ of unit tangent vectors at $P$ that are initial data for magnetic geodesics joining $P$ to $Q_1$ (and not passing through $Q_2$ en route) and another sequence $\{W_i\}$ of unit tangent vectors that are initial data for magnetic geodesics joining $P$ to $Q_2$ (and not passing through $Q_1$ en route). The sequence $\{V_i\}$ has a limit which, by the continuous dependence of magnetic geodesics on their initial data, serves as initial data for a magnetic geodesic from $P$ and $Q_1$. Likewise $\{W_i\}$ has a limit which yields initial data for a magnetic geodesic from $P$ to $Q_2$. By the definition of antipodes, every vector in $T_P{\tilde \Sigma}$ must serves as initial data for a magnetic geodesic going to a lift of $q$, then $T_P{\tilde \Sigma}$ consists of two closed sets: the initial tangents of magnetic geodesics bound for $Q_1$ and the initial tangents of magnetic geodesics bound for $Q_2$.

By construction, neither set is empty. If these sets are disjoint, the sphere of unit tangent vectors at $P$ must have two connected components, which occurs only if it is ${\mathbb S}^0$ and $\Sigma$ is one-dimensional. Otherwise, these sets cannot be disjoint, which implies that one of the limit curves passes (smoothly) through both $Q_1$ and $Q_2$. But this segment would project to a closed, nontrivial, null geodesic loop in $\Sigma$ that begins and ends at $q$. Such a loop would have to be past-directed when it leaves $q$ but future-directed when it returns, contradicting time orientability, and therefore contradicting the assumption that spacetime is future- and past-distinguishing.
\end{proof}

\begin{corollary}[Simple connectivity of spacetime]\label{corollary2.9}
The existence of spacetime antipodes in a conformally stationary de Sitter-like spacetime implies that the spacetime is simply connected.
\end{corollary}

\begin{proof}
By the assumptions of the existence of spacetime antipodes and a stationary conformally Killing vector field, quotient manifold antipodes exist and we may define the antipodal map $A^*$. Then by Lemma \ref{lemma2.8} the quotient manifold $\Sigma$ is simply connected. But spacetime is homeomorphic (indeed diffeomorphic) to ${\mathbb R}\times \Sigma$.
\end{proof}

\subsection{Integrals in the tangent bundle}\label{subsection2.3}
We now reparametrize magnetic geodesics using the reparametrization
\begin{equation}
\label{eq action time}
s(t,z) := \int_0^ta(\phi_u(z))\,du .
\end{equation}

\begin{remark}\label{remark focusing assumption}
With the change of parametrization $t\rightarrow s(t,z)$ given by \eqref{eq action time}, a 
null geodesic from $p\in\mathscr{I}^-$ that ends at its spacetime antipode (as in Definition \ref{definition2.7}) projects to a curve $\sigma$ in the quotient manifold $(\Sigma,h)$ that obeys 
    \begin{equation}
    \label{eq2.17}
        \sigma(T)=A^*(x).
    \end{equation}
\end{remark}

Since $s(t,z)$ is monotonic in $t$ for fixed $z$, we can invert $s(t,z)$ to get $t(s,z)$. Let $\psi_s:=\phi_{t(s)}$ be the flow parametrized by $s$. Let $X_H\in\mathfrak{X}(S\Sigma)$ be the generator of $\phi_t$:
\begin{equation}
\label{eq2.18}
\frac{d}{dt}\phi_t(z) = X_H(\phi_t (z)).
\end{equation}
The corresponding reparametrized flow $\psi_s(z) = \phi_{t(s)}(z)$ has generator 
\begin{equation}
\label{eq2.19}
\hat{X} = \frac{X_H}{a}.
\end{equation}
Then
\begin{equation}
\label{eq2.20}
\hat{X}(\psi_s(z)):=\frac{d}{ds}\psi_s(z) = \frac{dt}{ds}\frac{d}{dt}(\phi_t(z)) = \frac{1}{a(\phi_t (z))} X_{H}(\phi_t (z)) .
\end{equation}

Recall that the Liouville measure $\mu_L$ is invariant under $\phi_t$, i.e. $(\phi_t)_* \mu_L=\mu_L$, if and only if
\begin{equation}
\label{eq2.21}
\int_{S\Sigma}X_H (f)d\mu_L = 0
\end{equation}
for every smooth test function $f:T\Sigma\rightarrow \mathbb{R}$.
Since a reparametrization rescales the invariant measure, i.e. if $d\hat{\mu}_L :=  a\, d\mu_L$, then
\begin{equation}\label{eq2.22}
\int_{S\Sigma} \hat{X}(f)d\hat{\mu}_L = \int_{S\Sigma} X_H(f)\,d{\mu}_L = 0,
\end{equation}
the measure $\hat{\mu}_L$ is invariant under the flow $\psi_s$ as well: 
\begin{equation}\label{eq invariance measure under psi}
    (\psi_s)_*\hat{\mu}_L=\hat{\mu}_L.
\end{equation}
Then we have the following.

\begin{proposition} \label{proposition integrable F}\label{proposition2.11}
    Let $G:S\Sigma \rightarrow \mathbb{R}$ be an integrable function. Then
\begin{equation}
\label{eq2.24}
        \int_{S\Sigma}\int_0^T G(\psi_s(z))\,a(z)\; ds\, d\mu_L(z) = T \int_{S\Sigma}G(z)\,a(z)\;d\mu_L(z).
    \end{equation}
\end{proposition}

\begin{proof}
    \begin{equation}
    \label{eq2.25}
    \begin{split}
        \int_{S\Sigma}\int_0^T G(\psi_s(z))\; ds\,d\hat{\mu}_L(z) =&\, \int_0^T\int_{S\Sigma} G(\psi_s(z))\;d\hat{\mu}_L(z)\,ds\\ 
        :=&\, \int_0^T\int_{S\Sigma} G(z)\; d\left ((\psi_s)_*\hat{\mu}_L\right )(z)\,ds\\
        =&\, \int_0^T\int_{S\Sigma} G(z)\;d\hat{\mu}_L(z)\,ds\\ 
        =&\, T\int_{S\Sigma} G(z)\;d\hat{\mu}_L(z),
    \end{split}
    \end{equation}
where we used the definition of the pushforward measure and the preservation of the Liouville measure $\hat{\mu}_L$ under the flow $\psi_s$ by \eqref{eq invariance measure under psi}, respectively in the second and third steps. Then, since $d\hat{\mu}_L = a\, d\mu_L$, we have
\begin{equation}
\label{eq2.26}
\int_{S\Sigma}\int_0^T G(\psi_s(z))\,a(z)\; ds\, d\mu_L(z) = T\int_{S\Sigma}G(z)\,a(z)\;d\mu_L(z).
\end{equation}
    
\end{proof}

\begin{corollary}\label{corollary2.12}
\begin{equation}
    \int_{S\Sigma}\left(\int_{\sigma} \omega \right ) a(z)\; d\mu_L(z) = T \int_{S\Sigma} \omega_x(v)\;d\mu_L(z). \label{equation T omega} 
\end{equation}
\end{corollary}

\begin{proof}
Choose the function $G$ in Proposition \ref{proposition integrable F} to be
\begin{equation}
\label{eq2.28}
G(z) := \frac{\omega_x(v)}{1-\omega_x(v)} = \frac{\omega_x(v)}{a(x,v)}.
\end{equation}
Then $G$ satisfies
\begin{equation}
\label{eq2.29}
G(z)\,ds = \frac{\omega_x(v)}{a(z)}\;a(\phi_t(z)) dt .
\end{equation}
For this choice of $G$, we have
\begin{equation}
\label{eq2.30}
\int_0^T G(\psi_s(z))ds = \int_0^{\tau(z)} \frac{\omega_{\sigma(t)}(\dot{\sigma}(t))}{a(\phi_t(z))}\;a(\phi_t(z))\,dt = \int_0^{\tau(z)} \omega_{\sigma{(t)}}(\dot{\sigma}(t))dt=: \int_{\sigma}\omega.
\end{equation}
Substitute \eqref{eq2.28} in the right-hand side of \eqref{eq2.24} and substitute \eqref{eq2.30} in the left-hand side.
\end{proof}

\begin{lemma} \label{lemma oddness and Liouville measure symmetry}
\phantom{}
\begin{itemize}
    \item [(i)] $\omega_x(v)$ is odd under $v \rightarrow -v$, i.e., $\omega_x(-v)=-\omega_x(v)$ for all $(x,v)\in S\Sigma$.
    \item [(ii)] The Liouville measure is symmetric under $v \rightarrow -v$, i.e. 
    \begin{equation}
    \label{eq2.31}
        \int_{S\Sigma}f(x,v)\, d\mu_L =\int_{S\Sigma}f(x,-v)\, d\mu_L.
    \end{equation}
\end{itemize}
\end{lemma}

\begin{proof}
Lemma \ref{lemma oddness and Liouville measure symmetry}.(i) follows from the linearity of $\omega$. Lemma \ref{lemma oddness and Liouville measure symmetry}.(ii) holds because the Liouville measure splits into vertical and horizontal pieces, and the vertical piece is just the usual round measure on an $(n-1)$-sphere.
\end{proof}

By (i) and (ii) of Lemma \ref{lemma oddness and Liouville measure symmetry}, we have 
\begin{equation} \label{equation omega is odd, hence vanishig integral}
    \int_{S\Sigma} \omega_x(v)\, d\mu_L(z) = 0.
\end{equation} 
Therefore Equations \eqref{equation T omega} and \eqref{equation omega is odd, hence vanishig integral}  imply that
\begin{align}
    \int_{S\Sigma}\left (\int_{\sigma_z} \omega \right ) a(z) \;d\mu_L(z) = 0. \label{equation vanishing integral}
\end{align}

Next we show that the Ma\~n\'e action of any other curve connecting antipodal points of the quotient manifold $(\Sigma,h)$ obtained as projections of null geodesics of the spacetime must be greater or equal than the value $T$ of the Ma\~n\'e action of every magnetic geodesic $\sigma|_{[0,\tau(z)]}$ connecting antipodal points; see \eqref{eq:T=2a}.
\begin{proposition}[Magnetic geodesics joining antipodes are minimizers]\label{proposition achronality}
    Suppose that $p=(-k,x)\in\mathscr{I}^-$ has a spacetime antipode $q=(k,A^*(x))\in\mathscr{I^+}\cap\left ( J^+(p)\backslash I^+(p)\right )$. Then all curves $c:[0,1] \rightarrow \Sigma$ joining $c(0) =x$ to its antipode $c(1) = A^*(x)$ must have Ma\~n\'e action $\mathscr{A}_\omega(c) \geq T$.
\end{proposition}

\begin{proof}
Without loss of generality, we may assume that $c$ is not a magnetic geodesic, as otherwise the result trivially holds. Suppose by way of contradiction that $\mathscr{A}_\omega(c) < T$, so $\epsilon := T - \mathscr{A}_\omega(c) > 0$. Set $F(\dot{c}):= |\dot{c}|_{h} - \omega(\dot{c})$. Then by definition $\mathscr{A}_\omega(c) = \int_0^1 F(\dot{c}(t))\,dt$. Consider the spacetime curve $\gamma(s) := (\eta(s),c(s))$ with  
\begin{align}
    \eta(s) := -k + \int_0^s F(\dot{c}(u))du + \epsilon s.
    \label{time component}
\end{align}
Clearly $\eta(0) = -k$ and $\eta(1) = -k+T=k$ since by definition $T:=2k$. Hence $\gamma(s)$ is a spacetime curve from $p = (-k,x)\in\mathscr{I^-}$ to $q = (k,A^*(x))\in\mathscr{I^+}$. Observe that
\begin{equation}
\label{eq2.35}
    \dot{\eta} = F(\dot{c}) +\epsilon = |\dot{c}|_{h} - \omega(\dot{c}) + \epsilon,
\end{equation}
hence  
\begin{equation}
\label{eq2.36}
    \bar{g}(\dot{\gamma},\dot{\gamma}) = -(\dot{\eta} +  \omega(\dot{c}))^2 + |\dot{c}|_{h}^2 = -(|\dot{c}|_{h} + \epsilon)^2 + |\dot{c}|_{h}^2 = -2\epsilon |\dot{c}|_{h} - \epsilon^2 <0.
\end{equation}
Thus $\gamma$ is a timelike curve from $p$ to its antipode $q$. This a contradiction because $q\in\left ( J^+(p)\backslash I^+(p)\right )$.
\end{proof}

\section{Finslerian Fermat manifolds} \label{section Finslerian Fermat manifolds}
\setcounter{equation}{0}

\noindent Following \cite{Caponio_Javaloyes_Sanchez}, \cite{Caponio_Germinario_Masiello}, and \cite{Caponio_Javaloyes_Masiello}, we recall basic definitions and key results of Finsler geometry necessary to prove the compactness of the quotient manifold of the conformal completion of a globally conformally stationary de Sitter-like spacetime satisfying the "focusing property", see Proposition \ref{proposition Sigma is compact} in \S\ref{section compactness}. 

\begin{definition}
    Let $\Sigma$ be a smooth, paracompact, connected manifold and $F: T\Sigma\rightarrow [0,\infty]$ be a continuous function. Then $(\Sigma,F)$ is a Finsler manifold if
    \begin{itemize}
        \item $F$ is smooth in $T\Sigma\setminus 0 ;$
        \item $F(x,\lambda v)=\lambda F(x,v)$ for every $(x,v)\in T\Sigma$ and $\lambda>0$; and
        \item $F^2$ is fibrewise strongly convex; i.e., the matrix whose $(i,j)$-entry $\frac{1}{2} \frac{\partial^2 (F^2)}{\partial v^i\partial v^j}(x,v)$ is positive definite for every $(x,v)\in T\Sigma\setminus 0$,
            \end{itemize}
    where $0$ denotes the zero section.
\end{definition}

In a mild abuse of notation, for $z=(x,v)\in T\Sigma$ we will denote $F(z)$ as $F(v)$ with $v\in T_x\Sigma$. Finsler metrics may not be reversible; in general $F(-v)\neq F(v)$. The \emph{reverse Finsler metric} is defined by $\tilde{F}(v):=F(-v)$. 

\begin{definition}[Geodesic in a Finsler manifold]
    A geodesic (affinely parametrized by arclength) in a Finsler manifold $(\Sigma,F)$ is a critical point of the energy functional
    \begin{equation}
        E_F(\sigma):=\int_a^b F^2(\dot{\sigma}(s))\, ds
    \end{equation}
    where the curves $\sigma$ belong to 
    \begin{equation}
        H^1([a,b],\Sigma):=\{\alpha:[a,b]\rightarrow\Sigma,\; \alpha\textrm{\ absolutely continous,}\; \int_a^b|\dot{\alpha}(s)|_h ds<\infty\}
    \end{equation}
    with fixed endpoints and $h$ any auxiliary Riemannian metric on $\Sigma$.
\end{definition}

The exponential map is defined by $\exp_x (v):=\sigma_v(1)$ where $\sigma_v$ is the unique geodesic of $F$ such that $\sigma_v(0)=x$ and $\dot{\sigma}_v(0)=v$. Analogously, the reverse exponential map $\widetilde{\exp}$ is defined as the exponential map associated to the reverse Finsler metric $\tilde{F}$.

\begin{definition}[Forward/Backward geodesic completeness]
    A Finsler manifold $(\Sigma,F)$ is \emph{forward geodesically complete} if the domain of every geodesic, parametrized with constant $F$-speed, can be extended to $(a,+\infty)$, for some $a\in\mathbb{R}$, and \emph{backward geodesically complete} if it can be extended to $(-\infty,b)$ for some $b\in\mathbb{R}$. $(\Sigma,F)$ is \emph{geodesically complete} if it is both forward and backward geodesically complete.
\end{definition}

The following are examples of non-reversible Finsler metrics.

\begin{definition}[Associated Randers metric]
    Let $(\Sigma,h)$ be a Riemannian manifold and $\omega$ a one-form on $\Sigma$ such that $|\omega_x(v)|<\sqrt{h_x(v,v)}$ for all $(x,v)\in T\Sigma$. The Randers metric $R^{\pm}$ on $(\Sigma,h)$ associated to $\omega$ is
    \begin{equation} \label{equation Randers metric}
        R^{\pm}(z):=\sqrt{h_x(v,v)}\,  \mp   \omega_x(v)
    \end{equation}
    with $z=(x,v)\in T\Sigma$. $R^-$ is called a reverse Randers metric.
\end{definition}

Our sign convention differs from the one used in \cite{Caponio_Germinario_Masiello}, which comes from a different sign choice for the one-form $\omega$ in the definition of a stationary metric. 

We now specialize to our setting, namely the case of a globally conformally stationary de Sitter-like spacetime $(M,g)$ with $g$ given by \eqref{eq1.3}. We let $(\Sigma,h)$ denote the quotient manifold of its conformal completion $(\bar{M},\bar{g})$ obtained by identifying points along integral curves of the conformally stationary Killing vector field. Let $(\mathcal{M}\simeq\mathbb{R}\times\mathcal{S},\tilde{g})$ be the standard stationary spacetime ($\tilde{g}$ given by \eqref{eq1.1}) in which $(M,g)$ conformally isometrically embeds.
We can incorporate magnetic structure defined by the metric $h$ and 1-form $\omega$ on the quotient manifold as a Finsler structure in the following sense.


\begin{definition}[Finslerian Fermat manifold/metric]\label{definition Finslerian Fermat manifold}
   Say that for all $(x,v)\in T\Sigma$ we have $|\omega_x(v)|<\sqrt{h_x(v,v)}$. Then the \emph{Finslerian Fermat manifold} is the manifold $\Sigma$ with the \emph{Finslerian Fermat metric} defined by
    \begin{equation}\label{eq Finslerian Fermat metric}
        F(x,v):=R^+(x,v):=\sqrt{h_x(v,v)} - \omega_x(v).
    \end{equation}
\end{definition}

\begin{remark}\label{remark finler metric well-defined}
    Since every slice $\{\eta=\textrm{const}\}$ is spacelike by Lemma \ref{lemma a is positive}, the condition $|\omega_x(v)|<\sqrt{h_x(v,v)}$ for all $(x,v)\in T\Sigma$ is automatically satisfied.
\end{remark}

The geodesics of the Finslerian Fermat manifold $(\Sigma,F:=R^+)$ are related to the null geodesics of $(\bar{M},\bar{g})$ by the following theorem. 

\begin{theorem}[Fermat principle, {\cite[Theorem 2.1]{Caponio_Germinario_Masiello}}, {\cite[Proposition 4.1]{Caponio_Javaloyes_Masiello}}] \label{theorem Fermat principle}
Let $p=(\eta_0,x_0)$ and $q=(\eta_1,x_1)$ with $\eta_1>\eta_0$. A future-pointing null curve $\gamma(s)=(\eta(s),\sigma(s))$ from $p$ to the timelike line $\mathbb{R}\times\{x_1\}$ is a geodesic of $(\mathcal{M},\tilde{g}/N^2)$ if and only if $\sigma$ is a pregeodesic of the Finslerian Fermat metric 
\begin{equation}
    R^+(x,v):=\sqrt{h_x(v,v)} - \omega_x(v),
\end{equation}
joining $x_0$ to $x_1$, parametrized by constant speed $\epsilon:=\sqrt{h(\dot{\sigma},\dot{\sigma})}$ and $\eta$ is given by
\begin{equation}\label{eq time difference fermat principle}
    \eta(s)=t(0)+\int_0^s R^+\left ( \sigma(u),\dot{\sigma}(u) \right )\, du.
\end{equation}
Analogously, if $\eta_1<\eta_0$ for past–pointing null curves one has to replace $R^+$ with $R^-$ and \eqref{eq time difference fermat principle} by
\begin{equation}
    \eta(s)=\eta(0) - \int_0^s R^-\left ( \sigma(u),\dot{\sigma}(u) \right )\, du.
\end{equation}
\end{theorem}

\begin{remark}
    The Fermat principle in {\cite[Theorem 2.1]{Caponio_Germinario_Masiello}} is formulated for stationary spacetimes with manifold topology $\mathcal{M}\simeq\mathbb{R}\times\mathcal{S}\ni (\eta,x)$. However the result still holds if $\eta$ is restricted to the compact interval $[-k,k]$, i.e., for null geodesics of the conformal completion $(\bar{M}=[-k,k]\times{\mathcal S},\bar{g}=\tilde{g}|_{\bar{M}}/N^2)$,  provided that the null geodesics meeting the boundary $\{\eta=\pm k\}\times {\mathcal S}$ are understood as restrictions of null geodesics of the extended spacetime $(\mathcal{M}\simeq\mathbb{R}\times{\mathcal S},\tilde{g}/N^2)$ as described in \S\ref{section introduction}.
\end{remark}

\begin{definition}
    Let $(\Sigma,F)$ be a Finsler manifold. The Finslerian distance is
    \begin{equation}
        d_F(x,y):= \inf_{\sigma\in C(x,y)} L_F (\sigma),
    \end{equation}
    where $C(x,y):=\{\alpha : \alpha\; \textrm{is piecewise smooth curve from $x$ to $y$}\}$ and 
    \begin{equation}
    L_F(\sigma):=\int_{a}^b F(\sigma(s),\dot{\sigma}(s))\, ds
    \end{equation}
    the Finslerian length of the curve $\sigma:[a,b]\rightarrow \Sigma$.
\end{definition}

\begin{remark}
    In general the Finslerian distance is not symmetric when the Finsler metric is not reversible since the length of a curve from $x$ to $y$ may not coincide with the length of the reversed curve from $y$ to $x$.
\end{remark}

\begin{definition}
    Let $(\Sigma,F)$ be Finsler manifold. A curve $\sigma:I\subseteq\mathbb{R}\rightarrow \Sigma$ is said to be minimizing on $[a,b]$ if and only if
    \begin{equation}
        d_F(\sigma(a),\sigma(b))=L_F(\sigma|_{[a,b]}).
    \end{equation}
\end{definition}

\begin{remark}
    If $\sigma$ has unit $F$-speed then $\sigma|_{[a,b]}$ is minimizing if and only if
    \begin{equation}
    \label{eq3.11}
        d_F(\sigma(a),\sigma(b))=b-a.
    \end{equation}
\end{remark}

\begin{definition}[forward/backward bounded]
    A subset $A\subset (\Sigma,F)$ is \emph{forward bounded} if there exist a point $x_0\in \Sigma$ and a radius $r>0$ such that $A$ is contained in the forward ball $B^+(x_0,r)$ :
    \begin{equation}
    \label{eq3.12}
        A\subset B^+(x_0,r):=\{x\in\Sigma :\, d_F(x_0,x)<r\}.
    \end{equation}
    A subset $A\subset (\Sigma,F)$ is \emph{backward bounded} if there exist a point $x_0\in \Sigma$ and a radius $r>0$ such that $A$ is contained in the backward ball $B^-(x_0,r)$ :
    \begin{equation}
    \label{eq3.13}
        A\subset B^-(x_0,r):=\{x\in\Sigma :\, d_F(x,x_0)<r\}.
    \end{equation}
\end{definition}

\begin{lemma}
    If the forward diameter $\diam(\Sigma) := \sup_{x,y\in\Sigma} d_{F}(x,y)$ is finite, then $\Sigma$ is forward bounded.
\end{lemma}

\begin{theorem}[{\cite[Theorem $6.6.1$, Proposition $6.5.1$]{Bao_Chern_Shen}}, {\cite[Theorem $2.1$]{Caponio_Javaloyes_Sanchez}}] \label{hopf-rinow thm}
    Let $(\Sigma,F)$ be a Finsler manifold. Then the following are equivalent:
    \begin{itemize}
        \item the generalized metric space $(\Sigma,d)$ is forward (resp. backward) complete;
        \item the Finsler manifold $(\Sigma,F)$ is forward (resp. backward) geodesically complete;
        \item at every point $x\in\Sigma$, $\exp_x$ (resp. $\widetilde{\exp}_x$) is defined on all $T_x\Sigma$;
        \item at some point $x\in\Sigma$, $\exp_x$ (resp. $\widetilde{\exp}_x$) is defined on all $T_x\Sigma$;
        \item the Heine--Borel property holds: every closed and forward (resp., backward) bounded subset of $(\Sigma,d)$ is compact.
    \end{itemize}
    Moreover, if any of the above conditions holds, $(\Sigma,F)$ is convex, i.e., every pair of points $x,y\in\Sigma$ can be joined by a minimizing geodesic from $x$ to $y$.
\end{theorem}

\begin{corollary} \label{corollary finite diameter + forward complete}
If $(\Sigma,F)$ has finite forward diameter and is forward geodesically complete, then $\Sigma$ is compact.
\end{corollary}

\section{Compactness of the quotient manifold} \label{section compactness}

\noindent We now state some facts about the Finslerian Fermat manifold associated to the conformal completion of a globally conformally stationary de Sitter-like spacetime, which will be used to prove the compactness of the quotient manifold in Proposition \ref{proposition Sigma is compact}.


\begin{proposition}[Geodesic completeness of $F$]\label{F geodesically complete}
    Let $(M,g)$ be a globally conformally stationary de Sitter-like spacetime with stationary conformal completion $(\bar{M},\bar{g})$. Suppose that the focusing property holds and the antipode map is an involution, as assumed in Theorem \ref{theorem main result}.
    Then the Finslerian Fermat manifold $(\Sigma,F)$ associated to the conformal completion is forward geodesically complete. If $F$ is a Riemannian Finsler metric, it is also backward geodesically complete.
\end{proposition}

\noindent In particular, if spacetime is static, then $\omega$ is a closed form and by Lemma \ref{lemma2.8}, it is exact. Then it may be set to zero (by redefining $\eta$ if necessary) and $F$ will be a Riemannian Finsler metric (whose associated Riemannian metric is the optical metric $h$).

\begin{proof}
Let $\sigma_1$ be a geodesic of $F$ with initial conditions $\sigma_1(0)=x$ and $\dot{\sigma}_1(0) = v$ such that $F(v)=1$. By Theorem \ref{theorem Fermat principle}, we can lift $\sigma_1$ to a null geodesic $\gamma_1(s)=(s-k,\sigma_1(s))$ of $(\bar{M},\bar{g})$. This null geodesic starts at $p=(-k,x)\in\mathscr{I}^-$ and reaches the antipode $q=(k,A^*(x))\in\mathscr{I}^+$ after time $s=2k$ by the focusing property. Thus $\sigma_1(2k) = A^*(x)$. Next consider another geodesic $\sigma_2$ with initial conditions $\sigma_2(0) := A^*(x)$ and $\dot{\sigma}_2(0) := \dot{\sigma}_1(2k)$. Lift this again to a null geodesic $\gamma_2(s)=(s-k,\sigma_2(s))$ of $(\bar{M},\bar{g})$. The latter starts at $p=(-k,A^*(x))\in\mathscr{I}^-$ and by the focusing property and Lemma \ref{A^* involutive} it reaches the antipode $q=(k,x)\in\mathscr{I}^+$ after time $s=2k$. Thus $\sigma_2(2k) = x$. Since these geodesics smoothly meet at $\sigma_1(2k)=\sigma_2(0)$, we can concatenate them to get a smooth geodesic $\sigma$ defined on the interval $(0,4k)$ by
\begin{equation}
\sigma(s):=
\begin{cases}
\sigma_1(s), & 0\le s\le 2k,\\
\sigma_2(s-2k), & 2k\le s\le 4k.
\end{cases}
\end{equation}
We can iterate the process and smoothly concatenate an infinite number of geodesic segments of $F$ to obtain one defined on $(0,+\infty)$, proving forward completeness. 

If $F$ is a Riemannian Finsler metric (so $\omega\equiv 0$), it is reversible (absolutely homogeneous of degree one), namely $F(-v)=F(v)$ for all $v\in T_x\Sigma$, and therefore it is also backward geodesically complete; see \cite[Chapter 6]{Bao_Chern_Shen}.
\end{proof}

\begin{corollary}\label{h is complete}
    Let $(M,g)$ be a globally conformally static de Sitter-like spacetime. Then the quotient manifold $(\Sigma,h)$ of its conformal completion is a complete Riemannian manifold.
\end{corollary}

\begin{proposition}[{\cite[Proposition $3.4$]{Herrera_Javaloyes}}] \label{prop causality_fermat distance}
Let $(\bar{M},\bar{g})$ be the stationary conformal completion of a globally conformally stationary de Sitter-like spacetime $(M,g)$ and let $(\Sigma,F)$ be the associated Finslerian Fermat manifold. Then 
\begin{itemize}
    \item [$a)$] $(\eta_0,x_0)\in I^-(\eta_1,x_1)$ if and only if $d_F(x_0,x_1)<\eta_1-\eta_0$; and
    \item [$b)$] if $(\eta_0,x_0)\in J^-(\eta_1,x_1)$, then $d_F(x_0,x_1)\leq \eta_1-\eta_0$.
\end{itemize}
\end{proposition}

\begin{proof}[Sketch of proof]
    {\cite[Proposition $3.4$]{Herrera_Javaloyes}} is stated for pre-Finsler metrics. As observed in \cite{Herrera_Javaloyes}, the result holds for Finsler metrics as well. Notice that {\cite[Proposition $3.4$]{Herrera_Javaloyes}} is formulated for stationary spacetimes with manifold topology $\mathbb{R}\times\Sigma\ni (\eta,x)$, but the result still holds if $\eta$ is restricted to the compact interval $[-k,k]$.
\end{proof}

\begin{corollary}\label{corollary sigma minimizing}
 If $p:=(-k,x_p)\in\mathscr{I}^-$ is null achronally related to its antipode $q:=(k,A^*(x_p):=x_q)\in\mathscr{I^+}$, i.e., $q\in\left ( J^+(p)\backslash I^+(p)\right )$, via a null curve $(\eta(s),\sigma(s))$ such that $\sigma$ has unit $F$-speed and $x_q=\sigma(T)$ for some $T>0$, then $d_F(x_p,x_q)=T=L_F(\sigma|_{[0,T]})$ and $\sigma|_{[0,T]}$ is minimizing. 
\end{corollary}

\begin{proof}
Since $(\eta(s),\sigma(s))$ is a null curve, we have
\begin{equation} \label{eq dot eta}
        \dot{\eta} = \sqrt{h(\dot{\sigma},\dot{\sigma})}-\omega(\dot{\sigma}) =: F(\dot{\sigma}).
    \end{equation}
Moreover $(-k,x_p)$ is null achronally related to its antipode $(k,A^*(x_p):=x_q)$, hence by Proposition \ref{prop causality_fermat distance} we have
    \begin{equation}
       d_F(x_p,\sigma(T)):= d_F(x_p,x_q)=\eta(T)-\eta(0).
    \end{equation}
However $\sigma$ has unit $F$-speed, therefore from \eqref{eq dot eta} we have
\begin{equation}
    \eta(T)-\eta(0)=\int_0^T \dot{\eta}(s)\, ds = \int_0^T F(\dot{\sigma}(s))\, ds = T=L_F(\sigma|_{[0,T]}).
\end{equation}
\end{proof}

We are now ready to prove the main result of this section.

\begin{proposition} \label{proposition Sigma is compact}
    Let $(M,g)$ be a globally conformally stationary 
    de Sitter-like spacetime with $g$ given by \eqref{eq1.3} and let $\frac{\partial}{\partial\eta}$ be the conformal Killing vector field. Let $(\Sigma,F)$ be the Finslerian Fermat manifold associated to its conformal completion. Suppose that each point $p\in\mathscr{I}^-$ has a null achronally related spacetime antipode $q\in\mathscr{I}^+$, i.e., $q\in \left ( J^+(p)\backslash I^+(p)\right ) \cap\mathscr{I}^+$. Then $\Sigma$ is compact.
\end{proposition}

\begin{proof}
By Theorem \ref{theorem Fermat principle} every null geodesic $\gamma(s):=(\eta(s),\sigma(s))$ projects to a geodesic $\sigma(s)$ in $(\Sigma,F)$, where $F$ is the Finslerian Fermat metric defined by
\begin{equation}
    F(v):=\sqrt{h_x(v,v)}-\omega_x(v)
\end{equation}
for all $v\in S_x\Sigma$. $F$ is well-defined since every $\eta$-level set is a spacelike hypersurface by Lemma \ref{lemma a is positive}. Along each curve $\sigma$, choose the parameter $s$ such that $F(\dot{\sigma})=1$. We have
\begin{equation}
    \bar{g}(\dot{\gamma},\dot{\gamma}) = -(\dot{\eta}+\omega(\dot{\sigma}))^2 + h(\dot{\sigma},\dot{\sigma}).
\end{equation}
Since $\gamma$ is a null curve, then
\begin{equation}
    \dot{\eta} = \sqrt{h(\dot{\sigma},\dot{\sigma})}-\omega(\dot{\sigma}) =: F(\dot{\sigma}).
\end{equation}
Therefore for every $s_1>s_0$, we have 
\begin{equation}\label{eq F-length}
    L_F(\sigma|_{[s_0,s_1]})=\eta(s_1)-\eta(s_0)=s_1-s_0.
\end{equation}

The focusing assumption (see Remark \ref{remark focusing assumption}) implies that for every fixed point $p\in\mathscr{I}^-$ and all directions $v$, $\sigma(0):=x_p$, there exists a fixed point $q\in\mathscr{I}^+$ (depending on $p$) and a $T>0$ such that
\begin{equation}
    \sigma(T) = x_q,
\end{equation}
where $x_q:=\pi(q)$ is the projection of $q$ to $\Sigma$. 
Now consider the Finslerian cut time 
\begin{equation}
    c_{x_p}(v) := \sup\{t>0 : d_F(x_p,\sigma(t))=t,\, \sigma(0)=x_p,\, \dot{\sigma}(0)=v\}.
\end{equation}
By Corollary \ref{corollary sigma minimizing}, we have $c_{x_p}(v)\geq T$. However $\sigma$ cannot minimize after $T$, hence for all $x_p\in\Sigma$ and all $v\in S_{x_p}\Sigma$ we have
\begin{equation}
    c_{x_p}(v) = T<\infty.
\end{equation}

Since $(\Sigma,F)$ is forward geodesically complete by Proposition \ref{F geodesically complete}, by Theorem \ref{hopf-rinow thm} there exists a minimizing $F$-geodesic $\alpha_w$ between any two points $y,z \in \Sigma$ for some direction $w\in T_y\Sigma$. Suppose that
\begin{equation}
    \alpha_w(0)=y,\quad \alpha_w(K) = z,
\end{equation}
with $\dot{\alpha}_w(0)=w$ and $F(\dot{\alpha}_w)=1$. Since $\alpha_w$ is minimizing between $y$ and $z$ and the cut time is equal to $T$ for every point in $S\Sigma$, we have 
\begin{equation}
    d_{F}(y,z) = L_F(\alpha_w)=\int_0^K F(\dot{\alpha}_w(s))\,ds=\int_0^K ds =K \leq c_y(w)=T.
\end{equation} 
Then  
\begin{equation} \label{diameter leq T}
    \diam(\Sigma) := \sup_{y,z\in\Sigma} d_{F}(y,z) \le T.
\end{equation}

On the other hand $d_{F}(x_p,x_q) = d_F(x_p,\sigma(T))= T$ by Corollary \ref{corollary sigma minimizing}, so
\begin{equation} \label{diameter geq T}
    \diam(\Sigma) \ge T.
\end{equation}
Thus Equations \eqref{diameter leq T} and \eqref{diameter geq T} imply that 
\begin{equation} \label{equation diameter Sigma}
    \diam(\Sigma)=T< \infty.
\end{equation}
Since $(\Sigma,F)$ is forward geodesically complete and has finite forward diameter, it must be compact by Corollary \ref{corollary finite diameter + forward complete}.
\end{proof}

\section{Blaschke manifolds} \label{section Blaschke}

\subsection{Background} Herein assume that $(\Sigma,h)$ is a complete connected Riemannian manifold with distance function $d_h$. Recall the following definitions and facts.
\begin{definition}[Cut time and cut locus]\label{definition5.1}
    For $x\in\Sigma$ and $v\in T_x\Sigma$, the \emph{cut time} of $(x,v)$ is defined by
    \begin{equation}
    \begin{split}
        c_x(v):=&\, \sup\{t>0 : \sigma_v|_{[0,t]} \text{ is minimizing},\, \sigma_v(0)=x,\, \dot{\sigma}_v(0)=v\} \\
        =&\, \sup\{t>0 : d_h(x,\sigma_v(t))=t,\, \sigma_v(0)=x,\, \dot{\sigma}_v(0)=v\}.
    \end{split}
    \end{equation}
    If $c_x(v)<\infty$, the \emph{cut point} of $x$ along $\sigma_v$ is the point $\sigma_v(c_x(v))\in\Sigma$. The \emph{cut locus} of $x$ in $\Sigma$, denoted by $\cut(x)$, is the set of all $y\in\Sigma$ such that $y$ is the cut point of $x$ along some geodesic. 
\end{definition}

\begin{definition}[Injectivity radius and diameter]
    We recall that the \emph{injectivity radius} of $\Sigma$ at $x$, denoted by $\inj(x)$, is defined by the supremum of all $a>0$ such that $\exp_x$ is a diffeomorphism from the ball $B_a(0):=\{v\in T_x\Sigma : |v|_h:=\sqrt{h_x(v,v)}<a\}$ onto its image. The \emph{injectivity radius of $\Sigma$} is
    \begin{equation}
        \inj(\Sigma):=\inf_{x\in\Sigma}\inj(x).
    \end{equation}
    The \emph{diameter} of $(\Sigma,h)$ is 
    \begin{equation}
        \diam(\Sigma):=\sup_{x,y\in\Sigma} d_h(x,y).
    \end{equation}
\end{definition}

\begin{proposition}[{\cite[Propositions 10.36, 10.32(b)]{Lee_book}}]\label{prop relation injectivity and cut time}
    \begin{equation}
        \inj(x)=\inf \{c_x(v) : v\in T_x\Sigma,\, |v|_h=1\}.
    \end{equation}
\end{proposition}

\begin{corollary}
    Let $(\Sigma,h)$ a connected compact Riemannian manifold. Then
    \begin{equation}
        \inj(\Sigma)\leq \diam(\Sigma).
    \end{equation}
\end{corollary}
\begin{proof}
    By definition for every $(x,v)\in T\Sigma$ and for $\sigma_v$ as in Definition \ref{definition5.1}, $d_h(x,\sigma_v(c_x(v)))=c_x(v)$. Therefore $c_x(v)\leq \diam(\Sigma)$. Now take the infimum over all $v\in S_x\Sigma$ and use Proposition \ref{prop relation injectivity and cut time}.
\end{proof}

\begin{definition}[Blaschke and wiedersehen manifolds]
    A \emph{Blaschke manifold} is a compact Riemannian manifold $(\Sigma,h)$ such that $\inj(\Sigma) = \diam(\Sigma)$. If, in addition, for every point $x\in\Sigma$ the cut locus $\cut(x)$ is a singleton, i.e., it consists of a single point, then $\Sigma$ is a \emph{wiedersehen manifold}.
\end{definition}

\noindent Although \cite{Besse} gives a different definition of a Blaschke manifold in {\cite[Definition 5.37]{Besse}}, the definitions are equivalent {\cite[Corollary 5.42]{Besse}}.

\begin{proposition}[{\cite[Proposition 5.57]{Besse}}] \label{prop singleton and sphere}
    Let $(\Sigma,h)$, $\dim\Sigma=d$, be 
    an oriented wiedersehen manifold. Then $\Sigma$ is diffeomorphic to the sphere ${\mathbb S}^d$.
\end{proposition}


\begin{theorem}[{\cite[D.1 Theorem]{Besse}},{\cite[Theorem 2]{Yang}}] \label{Berger theorem}
    Let $({\mathbb S}^d,g)$ be a Blaschke manifold on the $d$-dimensional sphere. Then $({\mathbb S}^d,g)$ is conformally isometric to the standard sphere $({\mathbb S}^d, \textit{can})$.
\end{theorem}

\noindent The $d=2$ case of Theorem \ref{Berger theorem} was first proved in \cite{Green}.

\subsection{Quotient manifolds as Blaschke manifolds on the $n$-sphere}
\begin{proposition}\label{prop static spacetime singleton}
    Let $\left ( M,g=u^{-2}(-d\eta^2+h)\right )$, $\dim M=n+1$, be a globally conformally static de Sitter-like spacetime and let $(\Sigma,h)$ be the quotient manifold of its conformal completion $(\bar{M},\bar{g}=-d\eta^2+h)$. If each $p\in\mathscr{I}^-$ has null achronally related spacetime antipode $q\in\mathscr{I}^+$, i.e., $q\in \left ( J^+(p)\backslash I^+(p)\right ) \cap\mathscr{I}^+$, then $(\Sigma,h)$ is conformally isometric to $({\mathbb S}^{n},\textit{can})$.
\end{proposition}

\begin{proof}
We follow along the lines of the proof of Proposition \ref{proposition Sigma is compact}. Since the spacetime here is assumed to be globally conformally static, the Finslerian Fermat metric $F$ becomes a Riemannian Finsler metric whose optical metric $h$ (see after Proposition \ref{F geodesically complete}) obeys the analogous Riemannian results. Riemannian versions of Proposition \ref{prop causality_fermat distance}, its Corollary \ref{corollary sigma minimizing}, and Corollary \ref{h is complete} hold for $h$. By Remark \ref{remark focusing assumption}, the focusing assumption of antipodal points implies that for all $v\in S_x\Sigma,\, x:=\sigma_v(0)$ and $\dot{\sigma}_v(0)=v$ then
\begin{equation}
    \sigma_v(T)=A^*(x).
\end{equation}
As shown in the proof of Proposition \ref{proposition Sigma is compact}, for all points $x\in \Sigma$ and all $v\in S_{x} \Sigma$, we have
\begin{equation}
    c_{x}(v)=T.
\end{equation}
Therefore the cut locus of every point $x\in\Sigma$ is a singleton:
\begin{equation}\label{eq singleton}
\begin{split}
    \cut(x) :=&\, \{ \sigma_v(c_x(v)) : v\in S_x\Sigma,\, c_{x_p}(v)<\infty\} = \{ \sigma_v(T) : v\in S_x\Sigma \}\\
    =&\, \{A^*(x)\}. 
\end{split}
\end{equation}
Moreover, since the cut time is independent of $(x,v)\in S\Sigma$ and is equal to $T$, by Proposition \ref{prop relation injectivity and cut time} we obtain
\begin{equation}
    \inj(\Sigma)=T.
\end{equation}
Furthermore the proof of Proposition \ref{proposition Sigma is compact} shows that $\diam(\Sigma)=T$ and that $\Sigma$ is compact. Hence $(\Sigma,h)$ is a Blaschke manifold. Since \eqref{eq singleton} holds for all $x\in\Sigma$, $(\Sigma,h)$ is wiedersehen. Moreover since $(\Sigma,h)$ is simply connected by Lemma \ref{lemma2.8}, it is orientable by {\cite[Theorem 15.43]{Lee_book_2}}. Hence Proposition \ref{prop singleton and sphere} $\Sigma$ is diffeomorphic to ${\mathbb S}^{n}$. Finally by Theorem \ref{Berger theorem} we get the thesis.

\end{proof}

\section{Proof of the main result} \label{section main proof}

\begin{proof}[Proof of Theorem \ref{theorem main result}]

Let $\gamma$ be a future-pointing null geodesic from $p\in\mathscr{I}^-$ to $p$'s spacetime antipode $q\in\mathscr{I}^+$. Let $\bar{\gamma}$ denote a reparametrization of $\gamma$ with reverse orientation; i.e., $\bar{\gamma}$ is a past-pointing null geodesic from $q$ to $p$. Define the magnetic geodesic $\sigma:=\pi\circ\gamma$, where $\pi$ is the Riemannian submersion $(\bar{M},\bar{g})\to (\Sigma,h)$ taking $\bar{M}$ to $\Sigma:=\bar{M}/\sim$ by identifying points along the extended integral curves of $\frac{\partial}{\partial \eta}$. Likewise define $\bar{\sigma}:=\pi\circ\bar{\gamma}$ (we do not assume that $\bar{\sigma}$ is a magnetic geodesic; we will show that it is). Then $\sigma$ and $\bar{\sigma}$ are also related by an orientation-reversing reparametrization. We take both parametrizations to be unit $h$-speed.

Denote the initial data for $\sigma$ to be $z:=(x,v)$, $\sigma(0)=x$, ${\dot \sigma}(0)=v$. Take $t\in[0,\tau(z)]$ to be the parameter along $\sigma$ and take $\bar{t}=\tau(z)-t$ to be the parameter along $\bar{\sigma}$. The antipodal point to $x$ is $A^*(x)=\sigma(\tau(z))$. Extend $v$ to the vector field $v(t):=\frac{d\sigma}{dt}=\dot{\sigma}$ along $\sigma$. Then $\dot{\bar{\sigma}}:=\frac{d\bar{\sigma}}{d\bar{t}}=-v(\tau(x)-\bar{t})$. The reversed curve $\bar{\sigma}$ is defined as 
\begin{equation}
\label{eq6.1}
\bar{\sigma} :[0,\tau(z)]\rightarrow\Sigma,\quad \bar{\sigma}(\bar{t}):=\sigma(\tau(z)-\bar{t}).
\end{equation}
Therefore we obtain
\begin{equation}
\label{eq6.2}
\begin{split}
\int_{\sigma}\omega :=&\, \int_{0}^{\tau(z)} \omega_{\sigma(t)} (\dot{\sigma}(t))\, dt = \int_{\tau(z)}^0 \omega_{\sigma(\tau(z)-\bar{t})}(\dot{\sigma}(\tau(z)-\bar{t})) (-d\bar{t})\\
=&\, -\int_0^{\tau(z)} \omega_{\bar{\sigma}(\bar{t})} \left(-\frac{d\bar{\sigma}}{d\bar{t}}\right ) (- d\bar{t})=- \int_0^{\tau(z)} \omega_{\bar{\sigma}(\bar{t})}(\dot{\bar{\sigma}})\, d\bar{t}\\
=&\, -\int_{\bar{\sigma}} \omega,
\end{split}
\end{equation}
where in the second step we changed integration variable to $\bar{t}:=\tau(z)-t$, in the third step we used the definition of $\bar{\sigma}$ and swapped the limits of integration and in the last step the oddness of $\omega$ by Lemma \ref{lemma oddness and Liouville measure symmetry}. Hence we have
\begin{equation}
\label{eq reversed curve}
\int_{\sigma}\omega =-\int_{\bar{\sigma}}\omega.
\end{equation}
Notice that both $\sigma$ and $\bar{\sigma}$ traverse the same  $h$-arclength 
\begin{equation}
\label{eq6.4}
    L_{h}(\sigma)=L_{h}(\bar{\sigma})=\int_0^{\tau(z)}dt=:L. 
\end{equation}
Since $\bar{\sigma}$ connects the point $A^*(x)$ to its antipode $x=A^*(A^*(x))$ by Lemma \ref{A^* involutive}, by Proposition \ref{proposition achronality} we have a lower bound for the action of the reversed curve $\bar{\sigma}$:
\begin{equation}
    \mathscr{A}_\omega(\overline{\sigma})\geq T:=\mathscr{A}_\omega(\sigma). \label{bound on action of reversed curve}
\end{equation}
By \eqref{eq:T=2a} the curve $\sigma$ satisfies
\begin{equation}
\label{eq6.6}
T = \mathscr{A_\omega}(\sigma) := L_{h}(\sigma) - \int_{\sigma} \omega=L- \int_{\sigma} \omega,
\end{equation}
while by \eqref{eq reversed curve} the reversed curve $\bar{\sigma}$ obeys
\begin{equation}
\label{eq6.7}
\mathscr{A_\omega}(\overline{\sigma}) := L_{h}(\overline{\sigma}) - \int_{\overline{\sigma}} \omega = L + \int_{{\sigma}}\omega.
\end{equation}
\noindent Thus \eqref{bound on action of reversed curve} implies
\begin{equation}
\label{eq6.8}
L + \int_{{\sigma}}\omega \geq L - \int_{\sigma} \omega,
\end{equation}
so that
\begin{equation}
   \int_{{\sigma}}\omega \ge 0. \label{equation integral omega non-negative}
\end{equation}
Moreover, recalling that $a(z)=1-\omega_x(v) > 0$ by Lemma \ref{lemma a is positive}, Equations \eqref{equation integral omega non-negative} and \eqref{equation vanishing integral} imply that
\begin{equation}\label{eq vanishing integral omega}
    \int_{{\sigma}}\omega =0
\end{equation}
for every $z \in S\Sigma$. So the reversed curve $\bar{\sigma}$ has the same Ma\~n\'e action as $\sigma$
\begin{equation}
\label{eq6.11}
    \mathscr{A}_\omega(\bar{\sigma})=\mathscr{A}_\omega(\sigma)=T,
\end{equation}
and therefore it minimizes the action as well, see Proposition \ref{proposition achronality}. Then by Remark \ref{remark euler-lagrange equation}, $\bar{\sigma}$ must also satisify the magnetic geodesic equation for the magnetic system $(\Sigma,h,\omega)$
\begin{equation}
\label{eq6.12}
D_{\overline{\sigma}}{\dot{\overline{\sigma}}} = Y({\dot{\overline{\sigma}}}).
\end{equation}
However $\dot{\bar{\sigma}}=-\dot{\sigma}$, so using that $Y(-v)=-Y(v)$ and using the linearity of the connection we have 
\begin{equation}
\label{eq6.13}
Y(\dot{\sigma})=Y(-\dot{\bar{\sigma}})=-Y(\dot{\bar{\sigma}})=-D_{\dot{\bar{\sigma}}} \dot{\bar{\sigma}}=-D_{-\dot{\sigma}}(-\dot{\sigma})=-D_{\dot{\sigma}}\dot{\sigma}=-Y(\dot{\sigma}),
\end{equation}
for all $\sigma$. Hence $Y(\dot{\sigma}) = 0$. Therefore for all vectors $v,w$
\begin{equation}
\label{eq6.14}
d\omega(v,w) = h(Y(v),w) = 0,
\end{equation}
and hence $\omega$ is a closed form. By Lemma \ref{lemma2.8}, $\Sigma$ is simply connected, so by the Poincar\'e lemma $\omega$ must be exact, i.e., $\omega = df$ for some (smooth) $f:\Sigma\rightarrow\mathbb{R}$. 
Therefore, transforming $\eta\rightarrow\eta' := \eta + f$ if necessary, the metric $\bar{g}$ becomes static. Moreover this coordinate change preserves the 
width of the domain
of the spacetime curve $\gamma(t)$ connecting $p=(-k,x)\in \mathscr{I}^-$ to its antipode $q=(k,A^*(x))\in \mathscr{I}^+$. Indeed from \eqref{eq vanishing integral omega} and the exactness of $\omega$ we have
\begin{equation}
\label{eq6.15}
f(A^*(x))=f(x),
\end{equation}
hence $\eta'(\tau(z))-\eta'(0)=\eta(\tau(z))-\eta(0)=2k = T$ by \eqref{eq:T=2a}. Since the spacetime must be globally conformally static, we can apply Proposition \ref{prop static spacetime singleton} and conclude that $(\Sigma,h)$ is conformally isometric to $({\mathbb S}^{n}, \textit{can})$. After normalizing $T =\pi$ by coordinate change $\eta' \rightarrow \frac{\pi}{T}\eta'$, we have that $(\Sigma,h)$ is isometric to $({\mathbb S}^{n}, \textit{can})$. Therefore $(M,g)$ is conformally isometric to de Sitter spacetime $\left ( \mathbb{R}\times {\mathbb S}^n,g_{dS}=-dt^2+\left ( \cosh^2t\right )\textit{can}\right )$.
\end{proof}

\begin{remark} \label{remark6.1}
Theorem \ref{theorem main result} requires that every $p\in\mathscr{I}^-$ is null achronally related to its spacetime antipode $q\in\mathscr{I}^+$, i.e., $q\in\left ( J^+(p)\backslash I^+(p)\right )$. Let $\left [-\frac{\pi}{2},\frac{\pi}{2} \right ]\times {\mathbb S}^{n}$ be the conformal completion of de Sitter spacetime. To see the need for the achronality condition, consider the region $\left [ -\frac{\pi}{2}, \frac{3\pi}{2}\right ] \times {\mathbb S}^{n}$ in the Einstein static universe, comprised of two copies of the conformal completion of de Sitter spacetime with the future boundary of the first copy identified with the past boundary of the second copy. Any point $\left ( -\frac{\pi}{2}, -x\right )$ would have spacetime antipodes at both $\left ( \frac{\pi}{2}, x\right )$ and $\left ( \frac{3\pi}{2}, x\right )$. Null geodesics joining $\mathscr{I}^-$ to $\mathscr{I}^+$ would project to great circles of $\left ( {\mathbb S}^n, \textit{can}\right )$. These null geodesics would cease to be achronal after the first spacetime antipode, but the second spacetime antipode would suffice for purposes of the theorem, and de Sitter spacetime is locally conformally isometric to this double cover spacetime. However, the conformal isometry would have a zero somewhere in the interior of the double cover, so it would fail to be a global conformal isometry.
\end{remark}


\addtocontents{toc}{\setcounter{tocdepth}{1}}

\begin{thebibliography}{10}

\bibitem{Bao_Chern_Shen}
{\sc Bao, D., Chern, S., Shen, Z.},
\newblock {\em An introduction to Riemann-Finsler geometry},
\newblock (Springer Verlag, New York; 2000).



\bibitem{Besse}
{\sc Besse, A.L.}
\newblock {\em Manifolds all of whose Geodesics are Closed},
\newblock Ergebnisse der Mathematik und ihrer Grenzgebiete 93,
\newblock (Springer, Berlin, 1978).

\bibitem{Caponio_Germinario_Masiello}
{\sc Caponio, E., Germinario, A.V., Masiello, A.},
\newblock {\em A unified framework for photon and massive particle hypersurfaces in stationary spacetimes},
\newblock preprint arXiv:2602.11883. 

\bibitem{Caponio_Javaloyes_Masiello}
{\sc Caponio, E., Javaloyes, M.{\'A}., Masiello, A.},
\newblock {\em On the energy functional on Finsler manifolds and applications to stationary spacetimes},
\newblock  Math. Ann. 2 (2011) 365--392.

\bibitem{Caponio_Javaloyes_Sanchez}
{\sc Caponio, E., Javaloyes, M.{\'A}., S{\'a}nchez, M.},
\newblock {\em On the interplay between Lorentzian Causality and Finsler metrics of Randers type},
\newblock Rev. Mat. Iberoam. 3 (2011) 919--952.

\bibitem{Galloway1} {\sc Galloway, G.J.}, \emph{Maximum principles for null hypersurfaces and null splitting theorems}, Ann. H. Poincar\'e 1 (3) (2000) 543--567.

\bibitem{Galloway2} {\sc Galloway, G.J.}, \emph{Some global results for asymptotically simple space-times}; in \emph{The conformal structure of space-times}, Geometry, Analysis, Numerics,
Eds J Frauendiener and H Friedrich. Lecture Notes in Physics 604 (Springer Verlag, New York, 2002).

\bibitem{GS} {\sc Galloway, G.J., Solis, D.A.}, \emph{Uniqueness of de Sitter space}, Class. Quantum Gravit. 24 (2007) 3125--3138.

\bibitem{Green}
{\sc Green, L.W.},
\newblock {\em Auf Wiedersehensfl\"{a}chen},
\newblock Ann. Math. 78 (1963) 289--299.


\bibitem{Harris} 
{\sc Harris, S.G.}, \emph{Conformally stationary spacetimes}, Class. Quantum Gravit. 9 (1992) 1823--1827.

\bibitem{Herrera_Javaloyes}
{\sc Herrera, J., Javaloyes, M.A.},
\newblock {\em Stationary–Complete Spacetimes with non-standard splittings and pre-Randers metrics},
\newblock  J. Geom. Phys. 163 (2021) 104120.

\bibitem{JS} 
{\sc Javaloyes, A.M., S\'anchez, M.},
\newblock {\em A note on the existence of standard splittings for conformally stationary spacetimes}, Class. Quantum Gravit. 25 (2008) 168001.

\bibitem{Lee_book}
{\sc Lee, J.M.},
\newblock {\em Introduction to Riemannian Manifolds},
\newblock second ed., 
\newblock Graduate Texts in Mathematics 176
(Springer, New York, 2018).

\bibitem{Lee_book_2}
{\sc Lee, J.M.},
\newblock {\em Introduction to Smooth Manifolds},
\newblock Graduate Texts in Mathematics 218
\newblock (Springer, New York, 2012).

\bibitem{Pat_Woolg}
{\sc Paternain, G., Woolgar, E.},
\newblock {\em Conformal boundary rigidity from null geodesic travel times},
\newblock preprint arXiv:2606.28689. 

\bibitem{Stefanov}
{\sc Stefanov, P.},
\newblock {\em The Lorentzian scattering rigidity problem and rigidity of stationary metrics},
\newblock  J. Geom. Anal. 34 (2024) 267.

\bibitem{Yang}
{\sc Yang, C.T.},
\newblock {\em Odd-dimensional wiedersehen manifolds are spheres},
\newblock J. Differ. Geom. 15 (1) (1980) 91--96.
\end{thebibliography}

\end{document}